\documentclass[aps,twocolumn,preprintnumbers,nofootinbib,superscriptaddress,showkeys,showpacs]{revtex4-2}
\usepackage{amsmath,amssymb,amsfonts,amsthm}
\usepackage{graphicx} \usepackage{array} \usepackage{bm}
\usepackage{palatino} \usepackage{mathpazo} 
\usepackage{supertabular} \usepackage{xcolor} \usepackage{orcidlink}

\usepackage{hyperref}
\hypersetup{colorlinks=true,
breaklinks=true,
pdfstartview=Fit,
linkcolor=magenta,
citecolor=blue,
urlcolor=blue}

\newcommand{\be}{\begin{equation}}
\newcommand{\ee}{\end{equation}}
\newcommand{\ba}{\begin{eqnarray}}
\newcommand{\ea}{\end{eqnarray}}
\newcommand{\bal}{\begin{align}}
\newcommand{\eal}{\end{align}}

\newcommand{\e}{\text{e}}
\newcommand{\dd}{\text{d}}
\newcommand{\ii}{\text{i}}

\newcommand{\bw}{\begin{widetext}}
\newcommand{\ew}{\end{widetext}}

\begin{document}
\begin{flushright}
	\href{https://dx.doi.org/10.1142/S0217732327500209}{DOI: 10.1142/S0217732327500209}
\end{flushright}

\title{Background-level correspondence between gravitational particle production and regularized-big-bang-singularity models}

\author{Mustapha Azreg-A\"{i}nou\,\orcidlink{0000-0002-3244-7195}}
\email{azreg@baskent.edu.tr}
\affiliation{Ba\c{s}kent University, Engineering Faculty, Ba\u{g}l{\i}ca Campus, 06780-Ankara, T\"{u}rkiye}

\begin{abstract}
We investigate the relationship between gravitational particle production and a generalized regularized-big-bang-singularity framework in a spatially flat, homogeneous Friedmann--Lema\^{\i}tre--Robertson--Walker spacetime. By comparing the corresponding background field and continuity equations and using the same coordinate-time parameter, we establish a macroscopic effective correspondence under an explicit mapping of the fluid variables and derive the associated coordinate-time production rate. We clarify that while this mapping does not imply microscopic or quantum-state equivalence between the two frameworks, it provides an exact effective-fluid duality at the Friedmann level that translates geometric lapse regularizations into equivalent open-system energy-transfer rates, enables closed-form background integration, and shows how entropy growth and cosmological perturbations can distinguish the two models. We then study a phenomenological lapse function for which the scale factor approaches a finite, nonzero value in the asymptotic past and subsequently evolves monotonically into an expanding phase. This solution is emergent rather than a bounce in the standard sense. For this background, we derive the scalar-field mode equation and its special-function solutions. In our numerical scheme, we specify a fourth-order adiabatic WKB initial state, verify ultraviolet convergence of the Bogolyubov spectrum, and implement fourth-order adiabatic subtraction for the renormalized stress-energy tensor.
\end{abstract}



\maketitle

\section{Introduction}
The Big Bang singularity represents a breakdown of current physical laws as it points to infinite density and temperature, and zero comoving volume. Infinities make it impossible to perform calculation of physical quantities, as the probability of transition, and make the notion of initial states undefined. General relativity is one of the theories that suffer from such a breakdown: Spacetime geodesics terminate in a finite cosmological time. These and other problems (collapse of causality, loss of predictability, etc) motivate the search for non-singular cosmological models.

Efforts aiming at explaining the non-formation of the initial singularity in the Big Bang suggest that quantum mechanical effects may temper the divergences in curvature, energy density, and temperature \cite{Ashtekar,Veneziano}. There are many theories that aim at resolving or regularizing the big bang singularity, to cite only a few~\cite{res1,res3,res4,res5,reg1,reg2}. 

The latest of these theories was made in~\cite{reg1,reg2,reg3} and it aims at regularizing the initial singularity at $t=0$ of the standard Friedmann-Lema\^{\i}tre-Robertson-Walker (FLRW) flat universe. The approach replaces the standard cosmic time coordinate $t > 0$ by an extended time $\tau\in \mathbb{R}$, then removes from the real $\tau$-axis the open interval $(-b,b)$. The antipodal points $\tau=-b$ and $\tau=b$ were identified and a new cosmic time coordinate $T$ was defined by a two-piecewise function.

A separate line of research describes gravitationally induced particle production in an expanding universe~\cite{GPPP1,GPPP2,GPPP3,cr0,cr1,cr2,cr3,Dehnen,Ford,KolbLong,Belfiglio2025,BelfiglioLuongoMengoni2024,BelfiglioUltralight2024,BelfiglioNonminimal2024,BelfiglioCCP2023}. In the adiabatic formulation, particle creation modifies the effective pressure and the usual continuity equation, while the entropy and particle number evolve according to balance equations. The resulting description is generally nonequilibrium, even when the entropy per particle is assumed constant. Comprehensive overviews of cosmological gravitational particle production and cosmological entanglement are given in Refs.~\cite{Ford,KolbLong,BelfiglioEntanglementReview}, while related mechanisms involving non-minimal couplings, geometric frame transformations, vacuum-energy transport, and spectator-field dark matter production have been explored in Refs.~\cite{Belfiglio2025,BelfiglioLuongoMengoni2024,BelfiglioUltralight2024,BelfiglioEntangle2024,BelfiglioNonminimal2024,BelfiglioCCP2023,BelfiglioGeomEnt2022}.

The purpose of this paper is to compare these two formalisms at the level of their background equations. We first summarize the particle-production description and the regularized-metric ansatz. We then derive the correspondence between the two sets of equations for a spatially flat FLRW universe and obtain a general expression for the production rate. A particular choice of the lapse function $f(t)$ is used to construct an emergent solution with a finite asymptotic-past scale factor and a subsequent expanding phase. Finally, we examine scalar-field modes on this background and discuss the additional state and renormalization input needed to define Bogolyubov coefficients and particle-number probabilities. The scope of the equivalence claim should be kept precise: equivalence of background equations under a mapping between variables does not, by itself, establish full physical equivalence of the two theories. Rather, the correspondence operates as an effective macroscopic duality at the level of homogeneous cosmological dynamics---much like the well-known background degeneracies between bulk-viscous fluids, modified gravity, and scalar-tensor frames. From a physical standpoint, establishing this exact map serves three concrete purposes: (i) it quantifies the precise effective energy-transfer rate $\Gamma(t)$ and negative creation pressure $p_{\text{c}}(t)$ needed to mimic a regularized-lapse geometry within standard FLRW gravity; (ii) it renders the background system analytically integrable via the equilibrium conservation law of the regularized frame, thereby providing closed-form backgrounds for quantum test-field calculations (the mathematical map is a
solution-generating procedure); and (iii) it pinpoints the physical observables---such as entropy production and non-adiabatic perturbations---where the two descriptions cease to be degenerate.

In Sec.~\ref{secprod} we introduce the gravitational particle production model and in Sec.~\ref{secreg} the regularization of the initial singularity model. In Sec.~\ref{secequiv} we show the equivalence of the two formalisms in flat FLRW and discuss its physical interpretation and domain of validity. In Sec.~\ref{secrate} we solve the general field equation for a fluid with constant equation-of-state parameter, then we specialize to a model whose scale factor tends to a finite constant in the past but grows in the future. A solution is found where the scale factor remains almost constant (nonzero) for a certain long period of universal time, after which the expansion rate increases. The particular Type-2 solution is monotonic and is not a standard bounce. In Sec.~\ref{secbogo} we derive the scalar-field mode equation and its analytic solutions. We set a fourth-order adiabatic WKB initial state, discuss UV convergence and adiabatic subtraction, and determine numerically the occupation number. We conclude in Sec.~\ref{secconc}. Details of some derivations are given in an appendix section.

\section{Cosmological matter and entropy production\label{secprod}}
We model the cosmological medium as a perfect fluid with an energy-momentum tensor (EMT)  given by
\begin{equation}\label{emt}
T^{\mu\nu}=\Big(\rho+\frac{p}{c^2}\Big)u^\mu u^\nu + pg^{\mu\nu}\,,
\end{equation}
where $u^\mu$ is the normalized four-velocity of the comoving fluid element ($u^\mu u_\mu =-c^2$), and ($p\,,\rho$) are the corresponding pressure and energy density measured in a localized inertial frame comoving with the fluid.

Matter and entropy are produced during the evolution of the universe~\cite{GPPP1}. In this particle-production description, the homogeneous particle-number density $n(t)$ and entropy density $s(t)$ obey balance equations with a homogeneous production rate $\Gamma(t)$. The corresponding total particle number $N(t)$ and total entropy $S(t)$ satisfy the analogous integrated relations. We assume $\Gamma(t)>0$ and constant entropy per particle, $\sigma = s/n$, as in the adiabatic particle-production framework~\cite{GPPP1,GPPP2}.

This process results in a negative pressure $p_c$ (the index {\textquotedblleft c\textquotedblright} is for creation or production), the value of which is determined by applying the laws of thermodynamics~\cite{GPPP1} applied to nonequilibrium states~\cite{GPPP2} (and references therein) with the assumption that the entropy per particle $\sigma$ is kept constant during evolution. If $\rho(t)$ denotes the homogeneous mass-energy density, then the balance equations for nonequilibrium states take the form~\cite{GPPP1,GPPP2}
\begin{align}
&\dot{n}+3~\frac{\dot{a}}{a}~n=\Gamma n \Longleftrightarrow \dot{N}=\Gamma N\,,\nonumber\\
\label{p1}&\dot{s}+3~\frac{\dot{a}}{a}~s=\Gamma s \Longleftrightarrow \dot{S}=\Gamma S\,,\\
&\dot{\rho}+3~\frac{\dot{a}}{a}~\Big(\rho+\frac{p}{c^2}\Big)=\Gamma \Big(\rho+\frac{p}{c^2}\Big)\,,\nonumber
\end{align}
where $p(t)$ is the homogeneous pressure of the perfect fluid. The function $a(t)$ is the scale factor of the Friedmann-Lema\^{\i}tre-Robertson-Walker (FLRW) universe, and the dot represents the derivative with respect to the universal time $t$
\begin{equation}\label{p2}
\dd s_{\text{c}}^2=-c^2\dd t^2+\frac{a(t)^2}{1-k r^2}~\dd r^2+r^2a(t)^2(\dd\theta^2+\sin^2\theta\dd\varphi^2)\,,
\end{equation}
where $k$ is the curvature constant.

In this formalism, the effective EMT is that of a perfect fluid with total pressure $p+p_{\text{c}}$ and $u^\mu=(1\,,0\,,0\,,0)$
\begin{equation}\label{eff}
T_{\text{eff}}^{\mu\nu}=\Big(\rho+\frac{p+p_{\text{c}}}{c^2}\Big)u^\mu u^\nu + pg^{\mu\nu}\,,
\end{equation} 
and it satisfies the usual (equilibrium) balance equation,
\begin{equation}\label{p3}
\dot{\rho}+3~\frac{\dot{a}}{a}~\Big(\rho+\frac{p+p_{\text{c}}}{c^2}\Big)=0\,,
\end{equation}
which, comparing with the third line in~\eqref{p1}, yields
\begin{equation}\label{p4}
p_{\text{c}}(t)=-\frac{\Gamma(c^2\rho+p)}{3}~\frac{a}{\dot{a}}\,.
\end{equation}

The field equations are those of FLRW using the effective EMT then replacing $p_{\text{c}}$ by the right-hand side of~\eqref{p4}~\cite{GPPP2,GPPP3}
\begin{align}
&\Big(\frac{\dot{a}}{a}\Big)^2 = \frac{8\pi G}{3}~\rho-\frac{c^2k}{a^2}\,,\nonumber\\
&\frac{\ddot{a}}{a} = -\frac{4\pi G}{3} \Big(\rho+\frac{3p}{c^2}\Big) + \frac{4\pi G}{3}\Gamma \Big(\rho+\frac{p}{c^2}\Big)~\frac{a}{\dot{a}}\,,\nonumber\\
\label{p5}&\dot{\rho}+3~\frac{\dot{a}}{a}~\Big(\rho+\frac{p}{c^2}\Big)=\Gamma \Big(\rho+\frac{p}{c^2}\Big)\,.
\end{align}

\section{Regularization of the initial singularity\label{secreg}}
Following Refs.~\cite{reg1,reg2}, we introduce a time-dependent function $f(t)$ in the temporal component of the FLRW metric. Unlike the specific choices considered in earlier work, $f(t)$ is left general at this stage but subject to $f'(t)>0$ if $f(t)>0$ 
\begin{equation}\label{r1}
\dd s_{\text{r}}^2=-c^2f(t)\dd t^2+\frac{a(t)^2}{1-k r^2}~\dd r^2+r^2a(t)^2(\dd\theta^2+\sin^2\theta\dd\varphi^2)\,.
\end{equation}
The scale factor is denoted by $a(t)$, while $\rho_M$ and $p_M$ represent the energy density and pressure measured in the comoving fluid frame for this metric ansatz. Substitution of
{\small 
\begin{equation}\label{emt2}
T^{\mu\nu}=\Big(\rho_M+\frac{p_M}{c^2}\Big)u^\mu u^\nu + p_Mg^{\mu\nu}\,,\quad u^\mu=(1/\sqrt{f}\,,0\,,0\,,0)\,,
\end{equation}}
into the field equations yields the system
\begin{align}
&\frac{1}{f}\Big(\frac{\dot{a}}{a}\Big)^2 = \frac{8\pi G}{3}~\rho_M - \frac{c^2k}{a^2}\,,\nonumber\\
&\frac{1}{f}\bigg[\frac{\ddot{a}}{a}+\frac{1}{2}\Big(\frac{\dot{a}}{a}\Big)^2-\frac{1}{2}~\frac{\dot{a}}{a}~\frac{\dot{f}}{f}\bigg] = -\frac{4\pi G}{c^2}~p_M-\frac{c^2k}{2a^2}\,,\nonumber\\
\label{r2}&\dot{\rho}_M +3\frac{\dot{a}}{a}\Big(\rho_M +\frac{p_M}{c^2}\Big)=0\,.
\end{align}
Eliminating the curvature parameter between the first two equations gives
\begin{equation}\label{r3}
\frac{\ddot{a}}{a} = -\frac{4\pi G}{3}~f \Big(\rho_M+\frac{3p_M}{c^2}\Big) +\frac{1}{2}~\frac{\dot{a}}{a}~\frac{\dot{f}}{f}\,.
\end{equation}

\section{Correspondence between the two formalisms in flat FLRW\label{secequiv}}
We now restrict attention to a spatially flat FLRW geometry ($k=0$). Comparing the first line in~\eqref{p5} with that in~\eqref{r2}, we obtain,
\begin{equation}\label{e1}
\rho=f\rho_M\,.
\end{equation}
If both descriptions share the same time-dependent equation-of-state parameter, $p(t)=c^2\omega(t)\rho(t)$ and $p_M(t)=c^2\omega(t)\rho_M(t)$, then Eq.~\eqref{e1} implies
\begin{equation}\label{e2}
p=fp_M\,.
\end{equation}
Substituting these last two relations into the continuity equation~\eqref{p5}, we bring it to the third line in~\eqref{r2} provided we take
\begin{equation}\label{e3}
\Gamma(t) = \frac{1}{1+\omega}~\frac{\dot{f}}{f}\,,
\end{equation}
which identifies the particle-production rate required for the two descriptions to correspond. Here $\omega$ may in general be time dependent, but the algebraic mapping is regular only where $1+\omega(t)\ne0$. In the explicit solution below we impose the stronger assumption $\omega(t)=\omega=\mathrm{constant}$, so that it can be treated as a parameter in the integration. The choice $\omega=1/3$ is a radiation-like equation of state; it is a convenient illustrative case, not a claim that the universe must be radiation dominated throughout the entire history. The radiation value is motivated only as a simple relativistic-fluid benchmark.

To show the equivalence of the second line in~\eqref{p5} and~\eqref{r3}, all we need to do is show that
\begin{equation}\label{e4}
\frac{1}{2}~\frac{\dot{a}}{a}~\frac{\dot{f}}{f} = \frac{4\pi G}{3}\Gamma \Big(\rho+\frac{p}{c^2}\Big)~\frac{a}{\dot{a}}\,,
\end{equation}
where Eqs.~\eqref{e1} and \eqref{e2} have been used. Using the expression~\eqref{e3} of $\Gamma$ together with $p=c^2\omega\rho$, we bring Eq.~\eqref{e4} to the first line in~\eqref{p5} after setting $k=0$. This establishes a correspondence between the background systems under the stated assumptions.

Since $f$ is subject to $f'(t)>0$ if $f(t)>0$, Eq.~\eqref{e3} ensures that $\Gamma>0$ and it remains finite where $f(t)>0$. Related frame- and parametrization-dependent comparisons between geometric and gravitational particle production have also been analyzed in Jordan and Einstein frames~\cite{BelfiglioLuongoMengoni2024} and in symmetry-breaking potentials transporting vacuum energy~\cite{BelfiglioNonminimal2024,BelfiglioCCP2023}.

The approach developed in~\cite{reg1,reg2} admits and supports the notion of particle production during the expansion of the universe. This has been made clearer in further developments in~\cite{reg3}. In fact, figure 3 of Ref.~\cite{reg3} depicts the irreversible arrow of entropy due to particle--anti-particle production. This is the gravitational particle production process, initiated in~\cite{GPPP1}, which yields nonequilibrium states and modified field equations~\cite{GPPP1,GPPP2,GPPP3,cr0,cr1,cr2}.

The correspondence derived in this section is an identity between homogeneous background equations after the variable redefinitions $\rho=f\rho_M$ and $p=fp_M$. It is not a derivation of a microscopic quantum production mechanism, nor does it establish equivalence of the underlying theories, their perturbations, or their quantum states. To make its physical status and utility completely transparent, we emphasize that Eqs.~\eqref{e1}--\eqref{e3} realize an \emph{effective-fluid duality} at the Friedmann level, conceptually analogous to representing modified-gravity corrections, bulk viscosity, or conformal frame rescalings as an effective energy-momentum source in general relativity:
\begin{enumerate}
\item In the particle-creation formalism, the metric is standard FLRW ($g_{00}=-c^2$) and the departure from adiabatic fluid dilution $\rho \propto a^{-3(1+\omega)}$ is driven by an open-system energy injection $\Gamma(t)>0$ accompanied by a negative creation pressure $p_{\text{c}}(t) = -(1+\omega)\rho\,\Gamma a/(3\dot{a})$. In the regularized-metric formalism, the matter sector obeys standard local conservation $\nabla_\mu T^{\mu\nu}=0$ ($\rho_M \propto a^{-3(1+\omega)}$), while the lapse function $f(t)$ rescales the clock rate relating coordinate time $t$ to proper time $\dd T = \sqrt{f(t)}\,\dd t$. Because $(\dot{a}/a)^2 = (8\pi G/3) f\rho_M$, the geometric factor $f(t)$ acts in the coordinate-time Friedmann equations as a time-dependent multiplicative dressing of the active gravitational energy density, $\rho_{\rm eff}(t) = f(t)\rho_M(t)$. Whenever $\dot{f}>0$, this dressing slows down the dilution of $\rho(t)$ relative to $a^{-3(1+\omega)}$, which is gravitationally indistinguishable at the background level from continuous matter creation at rate $\Gamma = \dot{f}/[(1+\omega)f]$.
\item Even without equivalence of the underlying quantum states or microphysics, this duality has direct physical and practical value. First, background cosmological observables (such as the Hubble expansion history $H(t)$, luminosity/angular-diameter distances, and effective equation of state $w_{\rm eff} = \omega + p_{\text{c}}/(c^2\rho)$) depend solely on the homogeneous Friedmann equations. Consequently, phenomenological bounds on $\Gamma(t)$ or $p_{\text{c}}(t)$ in particle-creation cosmologies immediately constrain the admissible regularization profiles $f(t)$, and conversely any regularizing ansatz $f(t)$ predicts a specific effective creation history. Second, the correspondence provides a powerful solution-generating and analytic tool: integrating the non-equilibrium system~\eqref{p5} directly for a prescribed $\Gamma(t)$ is often intractable, whereas transforming to the conserved variables $(\rho_M, p_M)$ in~\eqref{r2} decouples the continuity equation and allows closed-form solutions $a(t)$ and $a(\eta)$ to be constructed, which in turn serve as exact backgrounds for semiclassical quantum field calculations (Sec.~\ref{secbogo}).
\item Precisely because the correspondence is restricted to the homogeneous background, it also defines the sharp boundary at which the two models become physically distinguishable. In the thermodynamic particle-creation framework, the comoving entropy grows irreversibly as $\dot{S}/S = \Gamma > 0$ (with constant entropy per particle $\sigma = s/n$), and cosmological perturbations acquire an intrinsic non-adiabatic pressure perturbation $\delta p_{\rm nad}$ proportional to $\delta\Gamma$. By contrast, in the purely geometric lapse-regularized model~\eqref{r1}--\eqref{r2}, the fluid satisfies an equilibrium conservation law with zero intrinsic entropy production in the comoving frame unless additional quantum matter fields are quantized on the regularized spacetime (as analyzed in Sec.~\ref{secbogo}). Thus, linear perturbation growth, cosmic microwave background acoustic peaks, and entropy-generation bounds provide the physical tests capable of lifting the background degeneracy.
\end{enumerate}

\section{Particle-production rate and emergent solution\label{secrate}}

Particle production scenarios may have taken place in the pre- and post-inflationary phases~\cite{Veneziano,reg3,cr0,cr1,cr2,cr3}. As we shall see, this is also possible in pre-emergence phases. In some models anti-particle production is interpreted as a backward motion in time~\cite{reg3} when $a$ is an even function of $t$ and this corresponds to a symmetric regular collapse-bounce solution.

In this work, we are interested in functions $f(t)$ that yield a positive finite production rate for all $t\in \mathbb{R}$, $\lim_{t\to -\infty}\Gamma(t)=\text{const}>0$, $\lim_{t\to \infty}\Gamma(t)=0$, and $\lim_{t\to -\infty}a(t)=\text{const}>0$. For that purpose, we first need find solutions to Eqs.~\eqref{p5}.

\begin{figure*}[!htb]
\centering
\includegraphics[width=0.49\textwidth]{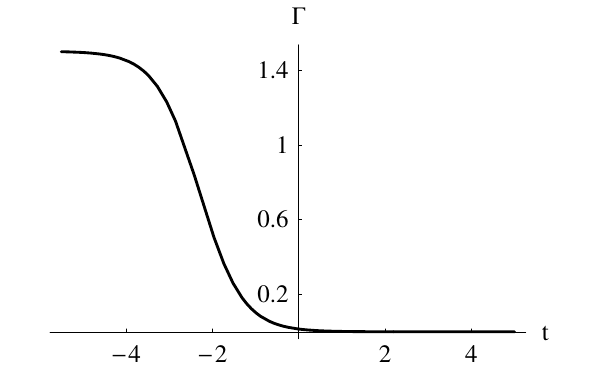} \includegraphics[width=0.49\textwidth]{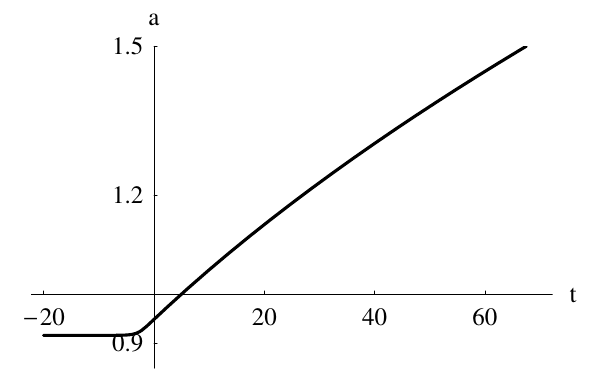}
\caption{\footnotesize{Plots of a Type 2 solution~\eqref{rp6}-\eqref{rp7}. Left Panel: the particle production rate $\Gamma(t)$}. Right Panel: The scale factor $a(t)$.}\label{fig1}
\end{figure*}
\begin{figure*}[!htb]
\centering
\includegraphics[width=0.49\textwidth]{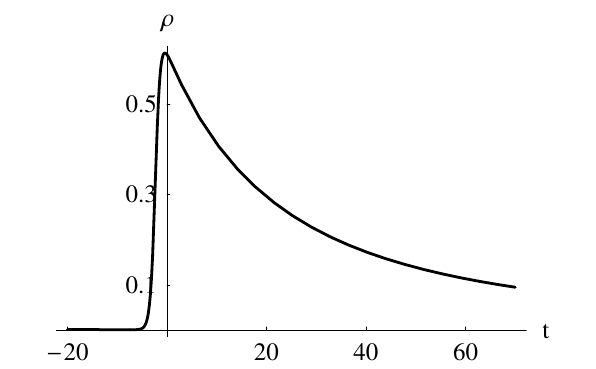}
\includegraphics[width=0.49\textwidth]{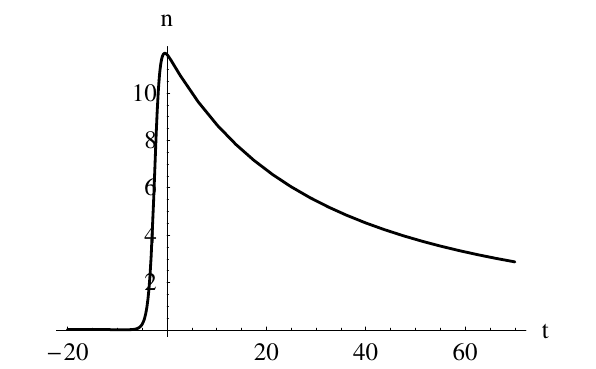}
\caption{\footnotesize{Plots of a Type 2 solution~\eqref{rp6}-\eqref{rp7}-\eqref{rp8}. Left Panel: The mass-energy density $\rho(t)$. Right Panel: The particle number density $n(t)$}.}\label{fig2}
\end{figure*}

Since Eqs.~\eqref{p5} are equivalent to the set of Eqs.~\eqref{r2}, we will solve~\eqref{r2} as follows, then convert to~\eqref{p5}. Assuming $p_M(t)=c^2\omega \rho_M(t)$, $\omega =\text{const}$ and $k=0$, the third line in~\eqref{r2} yields,
\begin{equation}\label{rp3}
\rho_M(t)=\rho_{M(0)}~a^{-3(1+\omega)}\,,\qquad \rho_{M(0)}\equiv\rho_M(t_0)\,,
\end{equation}
which, on substituting in the first line of~\eqref{r2}, we obtain taking $a(t_0)=1$
\begin{align}
&F(t)-F_0\equiv  \int_{t_0}^{t}\sqrt{f(x)}\,\dd x\,,\qquad F_0\equiv F(t_0)\,,\nonumber\\
&a(t)=\bigg[\Big(\frac{3A}{2}~(1+\omega)[F(t)-F_0]+1\Big)^2\bigg]^{\frac{1}{3(1+\omega)}}\,,\nonumber\\
&\rho_M(t)=\rho_{M(0)}~\bigg(\frac{3A}{2}~(1+\omega)[F(t)-F_0]+1\bigg)^{-2}=\frac{p_M(t)}{c^2\omega}\,,\nonumber\\
&\rho(t)=f(t)\rho_M(t)=\frac{p(t)}{c^2\omega}\,,\nonumber\\
\label{rp4}&A\equiv \sqrt{\frac{8\pi G\rho_{M(0)}}{3}}\,.
\end{align}
Here $F(t)\equiv \int_{}^{t}\sqrt{f(x)}~\dd x$ and $F(t)$ includes no additive constant term.

There are three types of solution depending on the sign of the constant
\begin{equation}\label{rp5}
\alpha\equiv 1-\frac{3}{2}~(1+\omega)AF_0\,.
\end{equation}

\begin{itemize}
\item Type 1: $\alpha >0$ and $\lim_{t\to -\infty}a(t)=\lim_{t\to \infty}a(t)=\infty$ $\Longrightarrow$ (symmetric or not) regular collapse-bounce solution;
\item Type 2: $\alpha >0$ and $\lim_{t\to -\infty}a(t)=\text{const}>0$ and $\lim_{t\to \infty}a(t)=\infty$ $\Longrightarrow$ bouncing solution from a finite value of $a$;
\item Type 3: $\alpha <0$ $\Longrightarrow$ $a(t)$ vanishes at some $t$ values and there are singularities at those $t$ values ($\rho$ diverges there). Multi-singular bounces or big bang solutions.
\end{itemize}

We are interested in Type 2 solutions. Let
\begin{equation}\label{rp6}
f(t)=\frac{\e^{\beta t}}{\e^{\beta t}+b^2}\,,
\end{equation}
where $\beta >0$ and $b>0$. This sigmoid-type lapse is chosen as a tractable phenomenological interpolation: it is positive and monotonic, tends to zero in the remote past, and tends to unity in the future. As we shall see, it makes $\Gamma$ finite in the coordinate $t$ and allows the scale factor to approach a finite positive limit. It is not derived from a microscopic matter model. The parameter $\beta$ sets the transition rate in coordinate time, while $b$ shifts the transition along the time axis and controls the early-time normalization of $f$. They affect the normalization and timing of $a$, $\rho$, and $n$ through the integral of $\sqrt f$, as well as the relation between coordinate and proper time. We have
\begin{align}
&\Gamma(t)=\frac{\beta b^2}{(1+\omega)(\e^{\beta t}+b^2)}\,,\nonumber\\
&a(t)=\bigg[\frac{3A}{\beta}~(1+\omega)\ln\bigg(\frac{\e^{\beta t/2}+\sqrt{\e^{\beta t}+b^2}}{\e^{\beta t_0/2}+\sqrt{\e^{\beta t_0}+b^2}}\bigg)+1\bigg]^{\frac{2}{3(1+\omega)}}\,,\nonumber\\
&\rho_M(t) =\frac{\rho_{M(0)}}{\bigg[\frac{3A}{\beta}~(1+\omega)\ln\bigg(\frac{\e^{\beta t/2}+\sqrt{\e^{\beta t}+b^2}}{\e^{\beta t_0/2}+\sqrt{\e^{\beta t_0}+b^2}}\bigg)+1\bigg]^2}\,,\nonumber\\
\label{rp7}&\rho(t)=f(t)\rho_M(t)\,.
\end{align}
For the set of parameters $\beta =2$, $b=0.1$, $\omega =1/3$, $A=0.01$, and $\rho_{M(0)}=0.5$, we obtain the plots of $\Gamma(t)$, $a(t)$, $\rho(t)$, and $n(t)$ as shown in Figs.~\ref{fig1} and \ref{fig2}. The constants $A$ and $\rho_{M(0)}$ are not independent: Eq.~(\ref{rp4}) imposes $A^2=8\pi G\rho_{M(0)}/3$. Thus the quoted numerical pair fixes the unit value of $G$ and must not be interpreted as two freely adjustable parameters. Likewise $F_0=F(t_0)$ is fixed by the chosen lower-limit convention for $F$ and by $t_0$; it is not an additional independent integration constant. The integration constant in $a(t_0)=1$ is fixed by the normalization at the reference time.  In the left panel of Fig.~\ref{fig1}, we plot the particle production rate $\Gamma(t)$ versus $t$. This rate has a finite positive limit of $\beta/(1+\omega)=3/2$ as $t\to -\infty$, and a vanishing limit as $t\to \infty$. It remains almost constant for $-\infty<t\leq -4$, then drops to 0. This constant is a rate per unit coordinate $t$, not per unit comoving proper time. For comoving observers the proper-time element is $\dd T=\sqrt{f(t)}\,\dd t$. Hence the locally measured rate is $\Gamma_T=\Gamma/\sqrt f$, which is not asymptotically constant in the past for this ansatz. In particular, the finite coordinate-time limit must not be interpreted as particle creation in a genuinely static spacetime: although $a(t)$ tends to a constant in the limit $t\to-\infty$ (see the right panel of Fig.~\ref{fig1}), the lapse is time dependent and the proper-time expansion rate is $H_T=(a^{-1}\dd a/\dd t)/\sqrt f$, which remains nonvanishing; hence the asymptotic past is an emergent dynamical regime rather than a static Minkowski spacetime.

In the right panel of Fig.~\ref{fig1}, we depict the plot of the scale factor $a(t)$ which has a \emph{finite positive} limit\footnote{This limit depends on the value of the parameters and is given by \[\bigg[\frac{3A}{\beta}~(1+\omega)\ln\bigg(\frac{b}{\e^{\beta t_0/2}+\sqrt{\e^{\beta t_0}+b^2}}\bigg)+1\bigg]^{\frac{2}{3(1+\omega)}}\] as $t\to -\infty$.} of $0.92$ as $t\to -\infty$ and remains almost constant for $-\infty<t\leq -4$, then increases indefinitely. This is not a bounce in the standard dynamical sense: the scale factor is monotonic and $\dot a(t)>0$ for finite $t$. It is more accurately described as an emergent, nearly static-past solution that evolves into expansion. The transition near $t\simeq-4$ is a rapid change in the expansion rate, not a minimum of $a(t)$.

As for the mass-density $\rho(t)$ and particle number density $n(t)$ in Fig.~\ref{fig2}, the plotted number density rises around the transition near $t\simeq-4$, reaches a maximum, and subsequently decreases as dilution by the expanding volume dominates. This feature is a change in the density evolution, not a bounce of the scale factor. 

The total particle number is given by
\begin{align}
&n(t)=n_0\bigg(\frac{f(t)}{f_0}\bigg)^{\frac{1}{1+\omega}}~\frac{1}{a(t)^3}\,,\quad n_0\equiv n(t_0),\,f_0\equiv f(t_0)\,,\nonumber\\
\label{rp8}&N(t)=N_0\bigg(\frac{f(t)}{f_0}\bigg)^{\frac{1}{1+\omega}}\,,\quad N_0\equiv N(t_0)\,,
\end{align}
where ($n(t),\,N(t)$) have been derived by integrating the first line in~\eqref{p1} with $\Gamma$ given by~\eqref{e3}. Expressions for the entropy density and total entropy are $s(t)=s_0(f/f_0)^{1/(1+\omega)}a(t)^{-3}$ and $S(t)=S_0(f/f_0)^{1/(1+\omega)}$, respectively, where $s_0\equiv s(t_0)$ and $S_0\equiv S(t_0)$. Since $f(t)$~\eqref{rp6} is an increasing function, $N(t)$ and $S(t)$ always increase.

\section{Bogolyubov coefficients and occupation number\label{secbogo}}

\subsection{Theory}
For a spatially flat geometry, we introduce conformal time $\eta (t)$ and rewrite the metric~\eqref{r1} in conformally flat form
\begin{equation}\label{b1}
\dd s_{\text{r}}^2=a(\eta)^2[-c^2\dd \eta^2+\dd r^2+r^2(\dd\theta^2+\sin^2\theta\dd\varphi^2)]\,.
\end{equation}
This yields
\begin{equation}\label{b2}
\eta =\int_{t_0}^{t}\frac{\sqrt{f(t')}}{a(t')}~\dd t'\,,
\end{equation}
where ($f(t),\,a(t)$) are given by~\eqref{rp6} and ~\eqref{rp7}. Pursuing with the example given in the previous section, we take\footnote{Not to be confused with the Bogolyubov $\beta$ coefficient.} $\beta =2$ and $\omega =1/3$ and we obtain
\begin{equation}\label{b3}
\eta =\frac{\sqrt{1+g(t)-g(t_0)}-1}{A}\,,
\end{equation}
allowing to write $a(\eta)$ as
\begin{equation}\label{b4}
a(\eta)=A\eta +1\,,
\end{equation}
where $g(t):=2A\ln\big(\e^{t}+\sqrt{\e^{2 t}+b^2}\,\big)$.

Before moving further, it is worth recalling Parker's particle creation and choice of state. Parker's construction defines particles by comparing positive-frequency mode bases in asymptotic regions where the adiabatic notion of frequency is well defined. Whereas standard scattering setups assume static (or sufficiently adiabatic) asymptotic past and future regions, our background differs: $a(\eta)=1+A\eta$ has no static future, and the past endpoint $\eta_{\rm in}$ is finite rather than\footnote{Our background $a(\eta)=1+A\eta$ expands linearly into the future and starts at a finite conformal time $\eta_{\rm in}=(a_{\rm in}-1)/A<0$, with $a_{\text{in}}=\sqrt{1+2A\big[\ln b -\ln(\e ^{t_0}+\sqrt{b^2+\e ^{2t_0}}\,) \big]}<1$.} $-\infty$. Consequently, geometry alone does not single out a unique asymptotic in-vacuum; instead, an adiabatic vacuum of specified order must be prescribed at $\eta_{\rm in}$. The resulting occupation numbers are state dependent; recent reviews and related studies emphasize the sensitivity of cosmological particle production and entanglement to the field content, coupling, and state choice~\cite{ParkerOriginal,BelfiglioEntanglementReview,Belfiglio2025,BelfiglioUltralight2024,BelfiglioEntangle2024,BelfiglioGeomEnt2022}. This is the main departure from the conventional Parker setup, not a new state-independent production law. Crucially, this section illustrates how the background correspondence operates in practice: the regularized-metric ansatz renders $a(\eta)$ linear in conformal time, permitting exact special-function solutions for quantized test fields. At the same time, it keeps clear the conceptual separation between two distinct levels of description: the macroscopic rate $\Gamma(t)$ in Sec.~\ref{secequiv} is a phenomenological fluid parameter encoding background energy transfer in the effective Friedmann equations, whereas the occupation numbers $|\beta_k^{\rm(ad,4)}|^2$ computed here measure mode-by-mode quantum excitations of a spectator scalar field propagating on that classical geometry (and depend on the chosen adiabatic vacuum and basis, without backreacting on the metric).
	

Analytic treatments of cosmological particle creation often define in- and out-particles by selecting positive-frequency bases in asymptotic or sufficiently adiabatic regimes~\cite{Ford,KolbLong,ParkerOriginal,Bernard,Parker}. Related studies have extended these calculations to spectator fields, geometric production, and entanglement~\cite{Belfiglio2025,BelfiglioLuongoMengoni2024,BelfiglioUltralight2024,BelfiglioNonminimal2024,BelfiglioCCP2023,BelfiglioEntangle2024,BelfiglioGeomEnt2022,BelfiglioEntanglementReview}. In the present background the mode equation, \eqref{b6}, is analytically solvable, but the finite past endpoint requires an explicitly chosen initial state, which is the aim of the next section.

Now, we consider a minimally coupled real scalar field $\phi$ in a curved spacetime. This is described by the Lagrangian density
\begin{equation}\label{eqL}
\mathcal{L}\propto \partial_\mu \phi\partial^\mu \phi + m^2\phi^2\,.	
\end{equation}
On introducing the auxiliary field $\chi := a(\eta)\phi$, the corresponding wave equation is~\cite{Mukhanov}
\begin{equation}\label{b5}
\chi '' - \Delta\chi +\Big(m^2a^2 - \frac{a''}{a}\Big)\chi =0\,,
\end{equation}
where the prime notation denotes derivatives with respect to $\eta$ and $\Delta$ is the Laplacian. In our case Eq.~\eqref{b4} yields $a''\equiv 0$. The scalar-field $\chi$ is then decomposed into Fourier modes $\chi_{k}$~\cite{Mukhanov}, \[\chi =\int \frac{\dd ^3\mathbf{k}}{(2\pi)^{3/2}}~\chi_{k}(\eta)\e ^{\ii \mathbf{k}\cdot\mathbf{x}}\,, \] each of which satisfies a time-dependent oscillator equation
\begin{equation}\label{b6}
\chi_{k} ''  +\omega_k^2(\eta)\chi_{k}=0\,,
\end{equation}
with effective frequency 
\begin{equation}\label{eqomega}
\omega_k^2(\eta):=k^2+m^2a^2(\eta)=k^2+m^2(A\eta +1)^2.	
\end{equation}
Equation~\eqref{b6} admits two linearly independent solutions ($\chi_{k,\,1},\,\chi_{k,\,2}$)
\begin{align}\label{l1}
&\chi_{k,\,1}=\e ^{-\ii m\eta}\e ^{-\ii mA\eta^2/2}\,H_\nu \Big(\frac{(-1)^{1/4}\sqrt{m}\,(1+A\eta)}{\sqrt{A}}\Big)\,, \\
&\nu := -\frac{1}{2} - \frac{\ii k^2}{2mA}\,,\nonumber\\
&\chi_{k,\,2}=\e ^{-\ii m\eta}\e ^{-\ii mA\eta^2/2}\,{}_1F_1\Big(\frac{1}{4} + \frac{\ii k^2}{4mA};\,\frac{1}{2};\,\frac{\ii m(1+A\eta)^2}{A}\Big)\,,
\end{align}
where $H_\nu(z)$ is the Hermite polynomial and ${}_1F_1(a;\,b;\,z)$ is the Kummer confluent hypergeometric function~\cite{wolfram}. Using the recurrence identity $H_\nu(z)=2zH_{\nu -1}(z)-2(\nu -1)H_{\nu -2}(z)$, it is straightforward to show that $\chi_{k,\,1}$ is solution to~\eqref{b6}. To show that $\chi_{k,\,2}$ is solution to~\eqref{b6} one has to use some existing recurrence identities relating ${}_1F_1(a;\,b;\,z)$ to its close neighbors~\cite{wolfram}. It is worth mentioning that the Wronskian of $\chi_{k,\,2}$ is 0, consequently ($\chi_{k,\,2},\,\chi_{k,\,2}^{*}$), where ($^{*}$) denotes complex conjugate, do not form a basis\footnote{This means that $\chi_{k,\,2}^{*}\propto \chi_{k,\,2}$ and, as a bonus, we obtain the identity
\begin{multline*}
{}_1F_1\Big(\frac{1}{4} - \frac{\ii k^2}{4mA};\,\frac{1}{2};\,-\frac{\ii m(1+A\eta)^2}{A}\Big)\equiv \exp\Big[-\frac{\ii m(1+A\eta)^2}{A}\Big]\\\times {}_1F_1\Big(\frac{1}{4} + \frac{\ii k^2}{4mA};\,\frac{1}{2};\,\frac{\ii m(1+A\eta)^2}{A}\Big)\,.	
\end{multline*}}
for the solution of~\eqref{b6}.

\subsection{Fourth-order adiabatic initial state, UV convergence, and adiabatic subtraction}
The exact solutions in~\eqref{l1} establish analytic solvability of the oscillator equation, but they do not by themselves select an initial quantum state. We therefore specify a finite-time fourth-order adiabatic state and integrate~\eqref{b6} numerically. Let $\omega_k^2=k^2+m^2a^2$, as given in~\eqref{eqomega}, a formal WKB-type solution to~\eqref{b6} is~\cite{BirrellDavies1982}
\begin{equation}\label{eqWKBtype}
\chi_{k}=(2W_k)^{-1/2}\exp[-\ii\int^\eta W_k(\eta')\dd\eta']
\end{equation}
with the WKB frequency $W_k$ satisfying
\begin{equation}\label{eqwkb}
W_k^2=\omega_k^2-\frac{1}{2}\frac{W_k''}{W_k}
+\frac{3}{4}\left(\frac{W_k'}{W_k}\right)^2.	
\end{equation}
where a prime denotes $\dd/\dd\eta$. The fourth-order frequency $W_k^{[4]}$ is obtained by iterating this equation and retaining terms through fourth adiabatic order\footnote{For completeness, the adiabatic expansion of a fourth-order quantity $q^{[4]}$ is written as $q^{[4]}=q^{(0)}+q^{(2)}+q^{(4)}$ where the superscript $(r)$ denotes adiabatic order $r$. The adiabatic expansion used in Eq.~\eqref{adinit} has been derived upon writing $W_k^{[4]}=\omega_k+W_k^{(2)}+W_k^{(4)}$, where $W_k^{(0)}=\omega_k=(k^2+m^2a^2)^{1/2}$ is of zeroth adiabatic order and each derivative of the scale factor raises the adiabatic order by one.}. The first terms are given by~\cite{Chu2017}
\begin{align}
W_k^{(0)}&=\omega_k,\nonumber\\
\label{eqW24}	W_k^{(2)}&=-\frac{\omega_k''}{4\omega_k^2}
+\frac{3(\omega_k')^2}{8\omega_k^3},\\
W_k^{(4)}&=\frac{\omega_k''''}{16\omega_k^4}
-\frac{5\omega_k'\omega_k'''}{8\omega_k^5}
-\frac{13(\omega_k'')^2}{32\omega_k^5}
+\frac{99(\omega_k')^2\omega_k''}{32\omega_k^6}\nonumber\\
&\quad -\frac{297(\omega_k')^4}{128\omega_k^7}.\nonumber
\end{align}

At the initial time we impose
\begin{align}
u_k(\eta_{\rm in})&=\frac{1}{\sqrt{2W_k^{[4]}(\eta_{\rm in})}},\nonumber\\
u_k'(\eta_{\rm in})&=\bigg[-\ii W_k^{[4]}-\frac{(W_k^{[4]})'}{2W_k^{[4]}}\bigg]_{\eta_{\rm in}}u_k(\eta_{\rm in}),
\label{adinit}
\end{align}
which gives the canonical Wronskian $u_k' u_k^{*}-u_k (u_k')^{*}=-\ii$. These initial data are the positive-frequency WKB data through fourth adiabatic order. In our numerical codes, the use of~\eqref{adinit} is applicable on momentum ranges where $W_k^{[4]}(\eta_{\rm in})$ is real and positive; if it is not positive, the fourth-order WKB expression does not define these initial data for that mode. As we shall see, this is precisely why the diagnostic in Fig.~\ref{figaduvmone} is restricted to $\bar k\equiv k/A\geq0.5$.

As we stated earlier, because the initial conformal-time endpoint $\eta_{\rm in}$ is finite, geometrically speaking we cannot select an asymptotic in-vacuum. We therefore prescribe a finite-time fourth-order adiabatic state by evaluating the normalized WKB mode and its first derivative at $\eta_{\rm in}$, with the fourth-order iterative frequency $W_k^{[4]}$. Other admissible initial states can be chosen; the finite-time occupation numbers will then in general change, and this state dependence is stated explicitly in this work. Related numerical initial-value formulations with arbitrary adiabatic initial states are discussed in~\cite{Habib1999}, while the general construction of adiabatic states is reviewed in~\cite{BirrellDavies1982}.

For completeness, the fourth adiabatic order is the order relevant to the ultraviolet subtraction of the stress-energy tensor in four spacetime dimensions. 

The exact equation~\eqref{b6} is then integrated from $\eta_{\rm in}$ to $\eta_{\rm out}$. At the final time we define a finite-time adiabatic particle basis using the same fourth-order WKB prescription; the resulting $|\beta_k^{\rm(ad,4)}|^2$ is explicitly a state- and time-dependent occupation number, not an asymptotic, state-independent observable. 

Now, let $U_k$ denote the normalized positive-frequency out mode
\begin{equation}\label{eq4th}
U_k(\eta)=\frac{1}{\sqrt{2W_k^{[4]}(\eta)}}
\exp\Big[-\ii\int_{\eta_{\rm out}}^{\eta}
W_k^{[4]}(\tilde\eta)\,\dd\tilde\eta\Big].
\end{equation}
Consequently,
\begin{align*}
U_k(\eta_{\rm out})&=\frac{1}{\sqrt{2W_k^{[4]}(\eta_{\rm out})}},\\
U_k'(\eta_{\rm out})&=\bigg[-\ii W_k^{[4]}(\eta_{\rm out})
-\frac{(W_k^{[4]})'(\eta_{\rm out})}
{2W_k^{[4]}(\eta_{\rm out})}\bigg]
U_k(\eta_{\rm out}).
\end{align*}
The Bogolyubov coefficient, related to the occupation number, is defined by the Klein--Gordon inner product
\begin{align}
\label{betadef}&\beta_k(\eta_{\rm out})=\big(U_k(\eta_{\rm out}),u_k(\eta_{\rm out})\big)_{\rm KG}\,,\qquad n_k=|\beta_k|^2,\\
&\beta_k(\eta_{\rm out})=\ii\left[U_k^*(\eta_{\rm out})u_k'(\eta_{\rm out})-U_k^{*\prime}(\eta_{\rm out})u_k(\eta_{\rm out})\right],\nonumber
\end{align}
where $(f,g)_{\rm KG}=\ii (f^*g'-f^{*\prime}g)$ for the time-dependent mode functions with the normalization used in Eq.~\eqref{adinit}. Now, decomposing $u_k$, whose initial value is given in~\eqref{adinit}, as $u_k=\alpha_k U_k+\beta_k U_k^*$, the coefficient of the negative-frequency out mode is $\beta_k=-(U_k^*,u_k)_{\rm KG}$, which gives the expression in Eq.~\eqref{betadef}.

For the stress-energy tensor we implement fourth-order adiabatic subtraction at the mode-integrand level. In four spacetime dimensions this is the order required for the stress tensor~\cite{BirrellDavies1982,Habib1999,Ferreiro2024}. For the minimally coupled scalar considered here, we set $H=a'/a$ and
\begin{equation}\label{eqEk}
\mathcal E_k=|u_k'-H u_k|^2+\omega_k^2|u_k|^2.	
\end{equation}
The renormalized energy density is evaluated as
\begin{equation}
\langle\rho_\phi\rangle_{\rm ren}=\frac{1}{4\pi^2a^4}\int_0^\infty \dd k\,k^2\Big[\mathcal E_k-\mathcal E_k^{(0-4)}\Big],
\label{rhoadsub}
\end{equation}
where the subtraction term is the expansion through fourth adiabatic order. It is written in terms of $\big(W_k^{(2)},\,P_k^{(1)},\,P_k^{(3)}\big)$ where
\begin{align*}
P_k^{(1)}=\frac{\omega_k'}{2\omega_k}+ H,\qquad
P_k^{(3)}=\frac{(W_k^{(2)})'}{2\omega_k}
-\frac{\omega_k'W_k^{(2)}}{2\omega_k^2},
\end{align*}
so that
\begin{multline}\label{eqE04}
	\mathcal E_k^{(0-4)}=\omega_k+\frac{(P_k^{(1)})^2}{2\omega_k}
	+\frac{(W_k^{(2)})^2}{2\omega_k}
	+\frac{P_k^{(1)}P_k^{(3)}}{\omega_k}\\
	-\frac{(P_k^{(1)})^2W_k^{(2)}}{2\omega_k^2}.
\end{multline}
This subtraction removes the quartic, quadratic, and logarithmic ultraviolet terms of the bare energy density~\cite{Parker}. We will often use the shorter notation $\rho_{\rm ren}$ instead of $\langle\rho_\phi\rangle_{\rm ren}$. Detailed derivation of Eq.~(\ref{eqE04}) is given in the Appendix.

\begin{figure*}[!htb]
	\centering
	\includegraphics[width=0.49\textwidth]{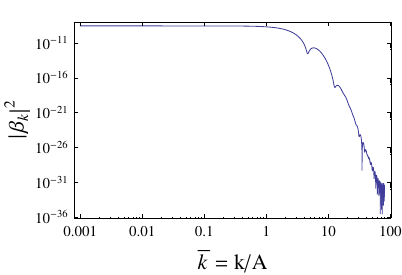}
	\includegraphics[width=0.49\textwidth]{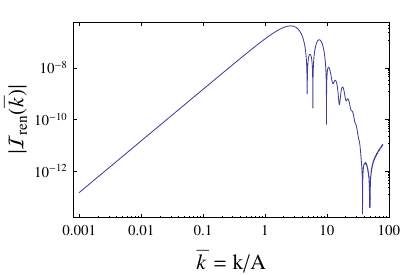}
	\caption{Fourth-order adiabatic numerical benchmark taking the dimensionless mass $\bar m=10$. Left: finite-time occupation number in the fourth-order adiabatic out basis. Right: absolute value of the fourth-order adiabatically subtracted energy-density integrand. The parameters and cutoff-convergence test are stated in the text.}
	\label{figaduv}
\end{figure*}
\begin{figure*}[!htb]
	\centering
	\includegraphics[width=0.49\textwidth]{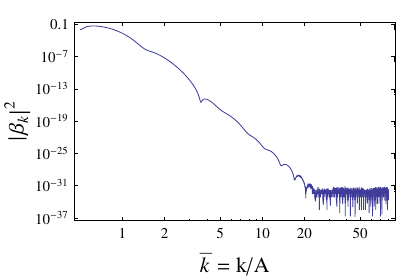}
	\includegraphics[width=0.49\textwidth]{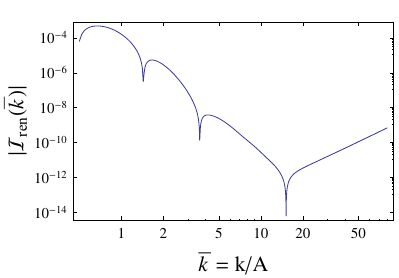}
	\caption{Fourth-order adiabatic finite-band diagnostic for dimensionless mass $\bar m=1$. Left: finite-time occupation number in the fourth-order adiabatic out basis. Right: absolute value of the fourth-order adiabatically subtracted energy-density integrand. The initial momentum grid begins at $\bar k=0.5$ because the fourth-order initial WKB frequency is not positive below this threshold for this parameter choice.}
	\label{figaduvmone}
\end{figure*}

\subsection{Results of numerical evaluations}

As a concrete benchmark tied to the background scale in Fig.~\ref{fig1}, we choose the representative value $m=10^{-1}$ and use $A=10^{-2}$, $a_{\rm in}=0.92$, $\eta_{\rm in}=(a_{\rm in}-1)/A=-8$, and $\eta_{\rm out}=84$, for which $a_{\rm out}=1.84$. We solve in the dimensionless variables $\bar\eta=A\eta$, $\bar k=k/A$, and $\bar m=m/A=10$. The integrated dimensionless energy density is $\bar\rho_{\rm ren}=1.26435\times10^{-6}$, corresponding to $\rho_{\rm ren}=A^4\bar\rho_{\rm ren}=1.26435\times10^{-14}$ in the chosen units. The numerical quadrature starts at $\bar k_{\min}=10^{-3}$, for which the omitted infrared contribution is negligible at the quoted precision. The occupation (defined in the finite-time fourth-order adiabatic out basis) and the dimensionless, fourth-order adiabatically subtracted energy-density integrand $\mathcal I_{\rm ren}$, including the phase-space and scale-factor prefactor ($\bar\rho_{\rm ren}=\int \dd\bar k\,\mathcal I_{\rm ren}$) are tabulated in Table~\ref{tab:mode-data}.

The ultraviolet-cutoff convergence of the dimensionless renormalized energy density $\bar\rho_{\rm ren}$ is given in Table~\ref{tab:uv-convergence}; the last two values, corresponding to $\bar k_{\max}=60,\,80$, differ by $3.8\times10^{-5}$ fractionally. The maximum Wronskian drift is below $10^{-14}$, and the fourth-order out-basis occupation at $\bar k=80$ is below $10^{-29}$. These checks demonstrate ultraviolet convergence for this specified benchmark. Figure~\ref{figaduv} displays the occupation and subtracted-integrand tails.

A second calculation is supplied to show the same diagnostic for the dimensionless mass $\bar m=m/A=1.0$. For this case the fourth-order initial WKB frequency is not positive in the deep infrared. We therefore start the numerical momentum grid at $\bar k_{\min}=0.5$, the lower edge at which the selected fourth-order initial frequency is positive over the grid. The cutoff sequence $\bar k_{\max}=20,40,60,80$ gives $\bar\rho_{\rm ren}=1.8655006\times10^{-4}$, $1.8655022\times10^{-4}$, $1.8655025\times10^{-4}$, and $1.8655023\times10^{-4}$, respectively, with maximum Wronskian drift below $1.1\times10^{-14}$. Figure~\ref{figaduvmone} shows the corresponding two-panel diagnostic.

\begin{table*}[!t]
\caption{Representative tabulated mode data for the fourth-order adiabatic benchmark. The occupation is defined in the finite-time fourth-order adiabatic out basis. $\mathcal I_{\rm ren}$ is the dimensionless, fourth-order adiabatically subtracted energy-density integrand, including the phase-space and scale-factor prefactor, so that $\bar\rho_{\rm ren}=\int \dd\bar k\,\mathcal I_{\rm ren}$. These values are selected from a 4000-point numerical data.}
\label{tab:mode-data}
\begin{ruledtabular}
\begin{tabular}{rcc}
$\bar k$ & $|\beta_{k}^{\rm(ad,4)}|^2$ & $\mathcal I_{\rm ren}(\bar k)$ \\
\hline
0.001 & 2.759625e-09 & 1.456129e-13 \\
0.501119 & 2.557922e-09 & 3.560594e-08 \\
1.00124 & 2.036276e-09 & 1.309313e-07 \\
2.00148 & 8.031988e-10 & 3.634329e-07 \\
5.00219 & 8.785483e-13 & -2.002972e-08 \\
10.0034 & 6.441908e-15 & -3.714480e-09 \\
20.0058 & 5.845803e-20 & -6.052765e-10 \\
39.9905 & 4.581488e-27 & 2.486039e-12 \\
59.9952 & 5.081374e-30 & -2.260752e-13 \\
80 & 9.099634e-30 & -2.411851e-12 \\
\end{tabular}
\end{ruledtabular}
\end{table*}

\begin{table}[!t]
\caption{Ultraviolet-cutoff convergence of the dimensionless renormalized energy density for the benchmark specified in the text.}
\label{tab:uv-convergence}
\begin{ruledtabular}
\begin{tabular}{rc}
$\bar k_{\max}$ & $\bar\rho_{\rm ren}$ \\
\hline
20 & $1.267397422078\times10^{-6}$ \\
40 & $1.264370926276\times10^{-6}$ \\
60 & $1.264400503079\times10^{-6}$ \\
80 & $1.264352291429\times10^{-6}$ \\
\end{tabular}
\end{ruledtabular}
\end{table}

\section{Conclusion\label{secconc}}
We have compared a generalized regularized-metric description with the adiabatic gravitational-particle-production framework in a spatially flat FLRW spacetime. Under the mapping between the fluid variables and the assumptions stated above, the background equations can be brought into correspondence, and the particle-production rate is determined by the time dependence of the metric function. As clarified in Sec.~\ref{secequiv}, this relation is an effective macroscopic duality at the Friedmann level rather than an equivalence of fundamental microphysics or quantum states: it translates the geometric lapse regularization into an equivalent effective creation pressure and open-system energy-transfer rate, allows closed-form background integration via the conserved variables $(\rho_M,p_M)$, and establishes a well-defined boundary---at the level of entropy growth and non-adiabatic perturbations---where the two descriptions become physically distinguishable. A particular choice of that function yields an emergent solution whose scale factor approaches a finite, nonzero value in the asymptotic past, remains nearly constant over an extended interval, and then increases monotonically.

For this background, the scalar-field mode equation admits special-function solutions. We have supplemented this analytic result with a numerical evolution from a specified finite-time fourth-order adiabatic state, verified Wronskian conservation, tested the ultraviolet cutoff dependence, and evaluated the renormalized energy density using fourth-order adiabatic subtraction. The finite-time occupation numbers remain dependent on the chosen state and final-time basis, and the calculation does not yet include semiclassical backreaction. The result therefore strengthens the mode analysis without extending the background correspondence into a claim of full quantum equivalence.

The next extensions are to investigate the dependence of the finite-time spectrum on the initial and final times and on the field mass, to include additional matter components without reducing them to a single constant equation-of-state parameter, and to solve the semiclassical Einstein equations with the renormalized stress-energy tensor as a source. The lapse function should also be derived from, or constrained by, a covariant matter or quantum-gravity model. Finally, perturbations of the metric and matter sectors should be compared in the two descriptions to quantify the non-adiabatic signatures that lift the background degeneracy.

\section*{Conflicts of interest}
The author declares no conflicts of interest.

\section*{Data availability statement}
There are no publicly available research data or software supporting this manuscript. Requests for further information or data should be sent to the authors.

\section*{Appendix: Detailed derivations of Eq.~(\ref{eqE04})\label{secaa}}
\renewcommand{\theequation}{A.\arabic{equation}}
\setcounter{equation}{0}

For a minimally coupled real scalar field~\eqref{eqL}, the stress tensor is
$T_{\mu\nu}=\partial_\mu\phi\partial_\nu\phi-\frac12g_{\mu\nu}[(\nabla\phi)^2+m^2\phi^2]$. In the spatially flat FLRW metric $\dd s^2=a^2(-\dd \eta^2+\dd \mathbf{x}^2)$, a comoving observer measures $\rho_\phi=T_{00}/a^2$, hence
\begin{equation}
\rho_\phi=\frac{1}{2a^2}
[(\phi')^2+(\nabla\phi)^2+m^2a^2\phi^2].
\label{eq:red-rho-phi}
\end{equation}
With $\chi=a\phi$, one has $\phi'=a^{-1}(\chi'- H\chi)$ and
$\nabla\phi=a^{-1}\nabla\chi$. Thus
\begin{equation}
\rho_\phi=\frac{1}{2a^4}
[(\chi'- H\chi)^2+(\nabla\chi)^2+m^2a^2\chi^2].
\label{eq:red-rho-chi}
\end{equation}
The Hermitian field in normalized modes reads
\[\hat\chi=\int \dd ^3k/(2\pi)^{3/2}
[\hat a_{\bf k}u_ke^{i{\bf k}\cdot{\bf x}}
+\hat a^\dagger_{\bf k}u_k^*e^{-i{\bf k}\cdot{\bf x}}],\] with $[\hat a_{\bf k},\hat a^\dagger_{\bf q}]
=\delta^3({\bf k}-{\bf q})$. Vacuum contractions yield
$|u_k'- H u_k|^2$, $k^2|u_k|^2$, and
$m^2a^2|u_k|^2$; their sum is exactly
$\mathcal E_k=|u_k'- H u_k|^2+\omega_k^2|u_k|^2$~(\ref{eqEk}). 

The vacuum mode sum is
\begin{equation}
\langle\rho_\phi\rangle_{\rm bare}
=\frac{1}{2a^4}\int\frac{\dd ^3k}{(2\pi)^3}\mathcal E_k = \frac{1}{4\pi^2a^4}\int_0^\infty \dd k\,k^2\mathcal E_k.
\label{eq:red-rho-3d}
\end{equation}
Subtracting the zeroth-, second-, and fourth-order WKB terms mode by
mode gives Eq.~(\ref{rhoadsub}). For the WKB mode, $u_k'=[-\ii W_k-W_k'/(2W_k)]u_k$ and
$|u_k|^2=1/(2W_k)$. Substitution into Eq.~(\ref{eqEk}) gives the exact WKB
expression
\begin{equation}
\mathcal E_k^{\rm WKB}=\frac{1}{2W_k}
\bigg[W_k^2+\omega_k^2+
\bigg( H+\frac{W_k'}{2W_k}\bigg)^2\bigg].
\label{eq:red-Ewkb}
\end{equation}
With $W_k=\omega_k+W_k^{(2)}+W_k^{(4)}+\cdots$, we have $H+W_k'/(2W_k)=P_k^{(1)}+P_k^{(3)}+\mathcal{O}(5)$. We expand $1/(2W_k)$ to fourth order and we retain only total orders
zero, two, and four in Eq.~\eqref{eq:red-Ewkb}. The zeroth-order
term is $\omega_k$; the second-order term is
$(P_k^{(1)})^2/(2\omega_k)$. At fourth order there are three
contributions: the square $(W_k^{(2)})^2/(2\omega_k)$, the cross
term $P_k^{(1)}P_k^{(3)}/\omega_k$, and the correction to the
denominator $-(P_k^{(1)})^2W_k^{(2)}/(2\omega_k^2)$. Their sum is
\begin{align}
\mathcal E_k^{(0-4)}={}&\omega_k+
\frac{(P_k^{(1)})^2}{2\omega_k}
+\frac{(W_k^{(2)})^2}{2\omega_k}
+\frac{P_k^{(1)}P_k^{(3)}}{\omega_k}\nonumber\\
&-\frac{(P_k^{(1)})^2W_k^{(2)}}{2\omega_k^2},
\label{eq:red-Ead}
\end{align}
which is Eq.~(\ref{eqE04}). 
This mode-by-mode subtraction and its fourth-order stress-tensor requirement in four dimensions follow Parker and Fulling and subsequent analyses \cite{ParkerFulling1974,FullingParkerHu1974,AndersonParker1987,BirrellDavies1982,Parker}.

\end{document}